# Discrete $k$-gap solitons in a trapped-ion quantum phononic time crystal

Yiming Pan[1*†], Danni Chen[1†], Hongtao Xu[1], Jie Zhang[2*]

[1] *State Key Laboratory of Quantum Functional Materials, School of Physical Science and Technology, and Center for Transformative Science, ShanghaiTech University, Shanghai 200031, China*

[2] *College of Science, National University of Defense Technology, Changsha, Hunan 410073, China*

## Abstract

Photonic time crystals open momentum gaps ($k$-gaps) and support nonlinear temporal localization, yet ultrafast modulation requirements and optical losses limit access to the quantum regime. Here we propose a trapped-ion quantum phononic time crystal that hosts discrete $k$-gap solitons and entangled phonon-pair dynamics. In a $^{40}Ca^{+}$ chain, Coulomb coupling mediates kilohertz radial-phonon hopping, percent-level trap modulation near twice the 3 MHz confinement frequency drives resonant phonon-pair creation, and an optical standing wave supplies local Kerr nonlinearity. For a seeded lattice wave, Kerr phase shifts arrest and reverse parametric growth, forming a sub-millisecond discrete $k$-gap soliton. When the lattice starts in the motional vacuum, parametric driving generates entangled counterpropagating phonon pairs. Kerr-induced phase diffusion prevents a complete return to the vacuum and drives burst-and-revival oscillations. A minimal quantum dimer captures this temporal localization and exhibits parity-locked site correlations that phonon-number-resolved readout can reveal. Our work thus opens a quantum-simulation route to nonlinear dynamics and active wave control via momentum gaps.

Spatially periodic media control wave propagation by opening frequency bandgaps in their linear Bloch spectrum. When nonlinearity balances dispersion or discrete diffraction, waves localize in space as gap solitons—either inside semi-infinite gaps of coupled waveguide arrays [1] or within finite Bragg bandgaps of periodic gratings [2].

Modulating a medium periodically in time creates the temporal counterpart: a photonic time crystal (PTC) that couples counterpropagating waves and opens a momentum gap ($k$-gap) bounded by non-Hermitian exceptional points [3, 4]. Modes inside the $k$-gap grow exponentially through parametric amplification. Introducing Kerr nonlinearity shifts their phase relative to the drive, arresting and reversing amplification to form a temporally localized $k$-gap soliton [3]. Bringing this mechanism to a discrete tight-binding lattice confines the linear spectrum to a finite band, allowing the modulation depth to tune the unstable momentum window across the Brillouin zone and form discrete $k$-gap solitons.

Realizing these dynamics—and extending them into the quantum regime—remains experimentally demanding. At optical and terahertz frequencies, opening a $k$-gap requires sub-cycle modulation strong enough to overcome absorption and radiative loss. Despite recent milestones in resonant gap enhancement [5], terahertz plasmonic PTCs [6], and optical time reflection [7], material dissipation still limits coherent few-photon evolution. While lower carrier frequencies relax modulation demands in microwave metasurfaces [8] and in macroscopic phononic lattices [9], thermal noise and classical readout still obscure quantum statistics. Meanwhile, recent theory predicts that quantization replaces a single classical pulse with vacuum-seeded pair entanglement and Kerr-induced collapse and revival [10]. Testing this physics calls for a low-loss platform uniting tunable parametric driving, Kerr nonlinearity, and single-quantum state preparation and readout.

Here we show how to build a quantum phononic time crystal in a linear chain of trapped $^{40}Ca^{+}$ ions. Treating each ion's radial motion as a lattice site, we combine Coulomb-mediated phonon hopping with local Kerr nonlinearity from an optical standing wave. We modulate the radial confinement at about 6 MHz, twice the 3 MHz trap frequency. This opens a phononic $k$-gap that amplifies counterpropagating phonon pairs. Paired with established motional control, ground-state cooling and number-resolved readout [11–14], this setup would let us track discrete $k$-gap solitons from classical waves down to individual phonons. Whereas a seeded chain forms a single temporally localized pulse, we find that starting from the motional vacuum generates entangled phonon pairs whose mean number remains nonzero after the first burst. Kerr phase diffusion drives burst-and-revival oscillations, and parity-locked correlations appear even in a two-ion dimer. More broadly, our approach turns trapped-ion chains into a controllable quantum testbed for exploring $k$-gap physics in time-varying media.

## Model and benchmark

We model a linear chain of $^{40}Ca^{+}$ ions in which strong transverse confinement turns one radial oscillation of each ion into a local bosonic site [15, 16], while Coulomb repulsion lets radial phonons hop coherently between neighbours, as observed experimentally [17]. To isolate the bulk $k$-gap mechanism, we first consider a uniform nearest-neighbour chain.

Modulating the radial confinement globally near twice the calibrated site frequency $\omega_r$—which absorbs static Coulomb and optical shifts—drives resonant phonon-pair creation [11, 18]. Because our kilohertz coupling rates lie three orders of magnitude below the megahertz trap frequency, we apply the rotating-wave approximation in a frame rotating at half the drive frequency (Methods). Choosing a convenient drive phase, we write the resonant Hamiltonian as

$$\frac{H_{\mathrm{eff}}}{\hbar} = \sum_n \left[ C_0 \left( a_{n+1}^{\dagger} a_n + \mathrm{h.c.} \right) + \frac{i\kappa}{2} \left( a_n^{\dagger 2} - a_n^2 \right) + \frac{\gamma}{2} a_n^{\dagger 2} a_n^2 \right]. \quad (1)$$

where $a_n$ annihilates a radial phonon at site $n$, and $C_0$, $\kappa$, and $\gamma$ denote the hopping, parametric pair-drive, and on-site Kerr angular frequencies.

In the mean-field limit, we introduce the phase-rotated amplitude $A_n = e^{-i\pi/4}\langle a_n \rangle$. This makes the parametric coupling real and yields the parametrically driven discrete nonlinear Schrödinger equation,

$$i\,\partial_t A_n = C_0 (A_{n+1} + A_{n-1}) + \kappa A_n^{*} + \gamma |A_n|^2 A_n. \quad (2)$$

Linearizing Eq. (2) for lattice spacing $a$ couples each Bloch mode of dimensionless quasimomentum $q = ka$ to its counterpropagating partner at $-q$, giving the rotating-frame quasifrequencies

$$\mu_q = \pm \sqrt{\Delta_q^2 - \kappa^2}, \Delta_q = 2C_0 \cos q. \quad (3)$$

Whenever $|\Delta_q| < \kappa$, $\mu_q$ becomes purely imaginary; this interval defines the $k$-gap, bounded by exceptional points at $|\Delta_q| = \kappa$ [4]. Modes inside this gap grow exponentially at rate $\Gamma_q = (\kappa^2 - \Delta_q^2)^{1/2}$, peaking at the zero-detuning momenta $q = \pm\pi/2$. Because mean-field dynamics vanish at zero amplitude, exciting a classical $k$-gap soliton requires a phase-locked seed, whereas quantum evolution under Eq. (1) proceeds directly from the motional vacuum.

To anchor our calculations to realistic experimental scales, we choose a $^{40}Ca^{+}$ benchmark ($m_{\mathrm{Ca}} \simeq 6.64 \times 10^{-26}$ kg) with radial trap frequency $\omega_r/2\pi = 3$ MHz and inter-ion spacing $a = 12$ μm (Methods) [Fig. 1(a,b)]. Expanding the transverse Coulomb interaction gives long-range couplings [15, 16]

$$J_{nm} \simeq \frac{e^2}{8\pi\epsilon_0 m_{\mathrm{Ca}} \omega_r |z_n - z_m|^3}, C_0 \simeq J_{n,n+1}. \quad (4)$$

yielding a nearest-neighbour hopping rate $C_0/2\pi \simeq 8.49$ kHz and natural time unit $C_0^{-1} \simeq 18.8$ μs (modelling a specific trap requires calibrating inhomogeneous spacings and $1/|n - m|^3$ tails). We generate the pair drive by weakly modulating the radial trap stiffness near $\Omega_d \simeq 2\omega_r \simeq 2\pi \times 6$ MHz,

$$\omega_r^2(t) = \omega_r^2[1 + h\cos(\Omega_d t + \phi_d)], \Omega_d \simeq 2\omega_r, \kappa \simeq \frac{h\omega_r}{4}. \quad (5)$$

as demonstrated via oscillating electrode potentials in $^{40}Ca^{+}$ traps [11]. Varying the calibrated stiffness modulation from $h = 0.40\%$ to $2.26\%$ tunes $\kappa/2\pi$ from 3 kHz up to the full-band instability threshold $2C_0/2\pi \simeq 17$ kHz.

To introduce on-site Kerr nonlinearity, we place each ion at an intensity minimum of an off-resonant optical standing wave $V_{\mathrm{sw}}(x) = V_0 \sin^2(k_L x)$ ($V_0 > 0$) [15, 16, 19]. Absorbing quadratic shifts into $\omega_r$ leaves a negative quartic self-Kerr rate

$$\gamma \simeq -\frac{4V_0(k_L x_{\mathrm{zpf}})^4}{\hbar}, x_{\mathrm{zpf}} = \sqrt{\frac{\hbar}{2m_{\mathrm{Ca}}\omega_r}}. \quad (6)$$

with zero-point spread $x_{\mathrm{zpf}} \simeq 6.49$ nm. Setting $\gamma/C_0 = -0.15$ gives $\gamma/2\pi \simeq -1.27$ kHz. Reaching this value requires choosing the laser detuning, intensity, and effective wavevector $k_{\mathrm{L}}$ within the Lamb–Dicke regime ($k_L x_{\mathrm{zpf}}(2n + 1)^{1/2} \ll 1$) while limiting photon scattering [20]. The proposed experiment proceeds from sideband ground-state cooling—optionally with a weak coherent seed—to evolution under the combined $2\omega_r$ drive and standing wave, followed by internal-state mapping and fluorescence readout of local phonon distributions and correlations [12–14] [Fig. 1(b,c)].

## Bulk *k*-gap and discrete soliton burst

We first examine how parametric driving reshapes the bulk phonon band in Fig. 1(d–f). Without modulation, the nearest-neighbour dispersion spans $\Delta_q/2\pi \simeq -17$ to 17 kHz and crosses zero at $q = \pm\pi/2$, where counterpropagating modes are resonant with the $2\omega_r$ drive [Fig. 1(d)]. Turning on a weak drive of $\kappa/2\pi = 3$ kHz ($h = 0.40\%$) folds and couples the $\pm q$ branches, opening symmetric $k$-gaps across $0.443\pi < |q| < 0.557\pi$ bounded by exceptional points at $|2C_0 \cos q| = \kappa$ [Fig. 1(e)]. Inside these intervals, Im $\mu_q \neq 0$ drives exponential growth, whereas modes outside retain real quasifrequencies and oscillate stably.

Increasing the modulation depth widens the unstable momentum window and accelerates amplification ($\Gamma_{\mathrm{max}} = \kappa$) [Fig. 1(f)]. Raising $h$ from 0.40% to 2.00% ($\kappa/2\pi = 15$ kHz) expands each $k$-gap to $0.155\pi < |q| < 0.845\pi$, leaving only narrow stable pockets near $q = 0$ and $\pm\pi$ while $\kappa < 2C_0$. Once the drive crosses the full-band threshold $2C_0/2\pi \simeq 17$ kHz—illustrated at $h = 2.4\%$ ($\kappa/2\pi = 18$ kHz)—instability overtakes the entire Brillouin zone.

To follow nonlinear evolution at $\kappa/2\pi = 3$ kHz—where early-time occupation grows on an *e*-folding timescale $(2\kappa)^{-1} \simeq 26.5$ μs—we simulate Eq. (2) on a periodic $N = 40$ chain with $\gamma/C_0 = -0.15$ from the weak standing-wave seed

$$A_n(0) = \varepsilon(1 - i)\cos\left(\frac{\pi n}{2}\right), \varepsilon = 0.01. \quad (7)$$

This profile superposes the maximally amplified modes $q = \pm\pi/2$ along the growing drive quadrature. In this standing-wave seed, even sites form bright antinodes of alternating sign while odd sites remain dark nodes. Because hopping from neighbouring bright sites cancels at every node, the standing-wave intensity retains its spatial period of $2a$ throughout the motion, making the localization purely temporal [Fig. 1(g,h)]. Without nonlinearity ($\gamma = 0$), this standing wave grows without bound [Fig. 1(h,i)], whereas a band mode outside the gap ($q = \pm\pi/4$) merely oscillates with bounded amplitude [Fig. 1(i)]. Turning on Kerr nonlinearity ($\gamma < 0$) qualitatively alters the trajectory: as phonon occupation builds up, the intensity-dependent phase shift detunes the mode from parametric gain and reverses energy flow back into the drive, forming a temporally localized discrete *k*-gap soliton [Fig. 1(g,i)].

Because odd-site nodes decouple the bright sites, each bright-site intensity $I_b(t) = |A_b(t)|^2$ follows the exact zero-energy homoclinic pulse in the weak-seed limit

$$I_b(t) = |A_b(t)|^2 \simeq \frac{2\kappa}{|\gamma|} \mathrm{sech}[2\kappa(t - t_0)]. \quad (8)$$

This solution describes a single temporal pulse that rises to a peak and then decays. The weak seed sets only the arrival time $t_0$, while $\kappa$ and $\gamma$ fix the peak occupation $I_{\mathrm{max}} = 2\kappa/|\gamma|$ and full width at half maximum $\mathrm{arcosh}(2)/\kappa$.

In our simulations, the pulse reaches $I_{\mathrm{max}} \simeq 4.71$ phonons at $\tau = C_0 t \simeq 15.22$ (0.29 ms) with a width of 69.9 μs before dropping back to $2.3 \times 10^{-3}$ by $\tau = 27$ (0.51 ms). Yet because this sub-millisecond burst starts from $2 \times 10^{-4}$ phonons per bright site and peaks below five phonons, classical mean-field theory captures only a coherent-state reference; resolving how vacuum fluctuations and discrete number statistics reshape this return requires a quantum treatment.

## Quantum nature of *k*-gap solitons

What happens when we remove the classical seed and drive the lattice directly from the motional vacuum? Following Ref. [10], we first isolate a resonant pair of counterpropagating Bloch modes $(+q, -q)$. In this reduced model, the $2\omega_r$ drive creates and annihilates phonons strictly in pairs. The state evolves from the vacuum within the entangled twin-Fock ladder $|\psi(t)\rangle = \sum_m c_m(t)|m, m\rangle$ of $m$ phonon pairs ($2m$ phonons total) [Fig. 2(a)]. Within this subspace, the reduced Hamiltonian $H = H_{\mathrm{pair}}/\hbar$ has matrix elements (Methods)

$$\mathcal{H}_{m,m} = \Gamma_{\mathrm{eff}}(3m^2 - m), |\mathcal{H}_{m+1,m}| = \kappa(m+1). \quad (9)$$

where $\Gamma_{\mathrm{eff}}$ is the mode-projected Kerr rate. Here the vacuum coupling $|H_{1,0}| = \kappa$ initiates spontaneous pair creation without a seed, while the $(m + 1)$ factor reflects bosonic stimulation. Crucially, the diagonal Kerr shift—combining self- and cross-Kerr terms—grows quadratically with $m$ and outpaces the linear pair drive at higher occupations, arresting runaway growth [Fig. 2(b)]. In units of a reference rate $v$ ($\tau = vt$), at $\kappa = v$, doubling $|\Gamma_{\mathrm{eff}}|/v$ from 0.10 to 0.20 cuts the first peak of $\langle m \rangle$ nearly in half, from 4.84 to 2.50.

Figure 2(e) contrasts this nonlinear quantum evolution ($\kappa/v = 1$, $\Gamma_{\mathrm{eff}}/v = -0.15$) with linear parametric amplification ($\Gamma_{\mathrm{eff}} = 0$). Without Kerr nonlinearity, the vacuum evolves into a two-mode squeezed state whose mean pair number $\langle m \rangle = \sinh^2(\kappa t)$ grows unchecked, already reaching 11.86 at $\tau = 1.95$. With Kerr nonlinearity, $\langle m \rangle$ instead peaks at 3.29 near $\tau \simeq 1.96$ and turns downward. Unlike the classical soliton in Fig. 1(i), however, the quantum occupation does not return to zero after the first burst. Different twin-Fock states accumulate quadratic Kerr phases at incommensurate rates. Quantum phase diffusion [10] thus leaves a residual occupation of $\langle m \rangle \simeq 0.65$ at $\tau \simeq 4.58$, followed by regrowth to 2.68 at $\tau \simeq 7.62$ and subsequent revivals.

Tracking the pair-number probabilities $P_m(\tau) = |c_m(\tau)|^2$ reveals how Kerr interference reshapes the quantum state beyond its mean occupation [Fig. 2(c,d)]. Near the first burst peak at $\tau = 2$ ($\langle m \rangle = 3.28$), vacuum weight drops to $P_0 \simeq 0.056$ while population peaks at $P_4 \simeq 0.346$ with a sharp interference dip at $P_2 \simeq 0.015$—departing starkly from the monotonic geometric distribution of a linear squeezed vacuum. During the return stage at $\tau = 4$, vacuum probability rebounds to $P_0 \simeq 0.778$, yet uncompensated Kerr phases leave residual tails such as $P_4 \simeq 0.090$ that prevent a full return. By $\tau = 7$, regrowth redistributes weight back across finite pair numbers ($\langle m \rangle = 2.12$), led by $P_1 \simeq 0.574$.

Setting $v = C_0 = 2\pi \times 8.49$ kHz ($h \simeq 1.13\%$ at 3 MHz) places the first peak at 36.7 μs and the three snapshots at 37.5, 75, and 131 μs. Probing this reduced momentum-pair model directly in a long chain, however, poses three practical hurdles: Bloch-mode projection dilutes the nonlinearity as $\Gamma_{\mathrm{eff}} = \gamma/N$, the twin-Fock truncation omits intermode scattering channels (Methods), and standard fluorescence detection resolves local site phonons rather than collective $\pm q$ modes (while certifying entanglement further requires phase-coherence witnesses). We therefore turn to a minimal two-ion dimer that retains the full two-mode Hilbert space and yields site-resolved correlations.

## Quantum PTC dimer

A two-ion dimer ($N = 2$) provides the simplest realization of Eq. (1), coupling two local radial modes through a single hopping bond $C_0$ under uniform pair driving $\kappa$ and on-site Kerr nonlinearity $\gamma$ [Fig. 3(a)] (Methods). Here the continuous Bloch band collapses to just two normal modes—symmetric and antisymmetric, $b_{\pm} = (a_1 \pm a_2)/2^{1/2}$—with linear detunings $\pm C_0$ and driven eigenvalues $E_{\pm} = \pm(C_0^2 - \kappa^2)^{1/2}$. As shown in Fig. 3(b), an exceptional point at $\kappa = C_0$ separates a stable regime ($\kappa < C_0$, real $E_{\pm}$) from a finite-size $k$-gap ($\kappa > C_0$, imaginary $E_{\pm}$). Mean-field phase-space portraits mirror this transition directly: at $\kappa = 0.5C_0$, trajectories trace closed orbits around the origin [Fig. 3(c)], whereas at $\kappa = 2C_0$ the origin turns into a hyperbolic saddle whose open trajectories diverge exponentially [Fig. 3(d)].

Adding Kerr nonlinearity ($\gamma = -0.15C_0$) tames this hyperbolic instability into a temporally localized loop. Along the $\mathrm{Im}\, A = 0$ cut of the antisymmetric mode ($A_2 = -A_1$) at $\kappa = 2C_0$, the linear effective Hamiltonian falls away from the origin like an inverted parabola, whereas the quartic Kerr term bends both wings upward into a Ginzburg–Landau-like double well [Fig. 3(e)] (Methods). In phase space, the two symmetric minima act as oscillation centres enclosed by a figure-eight pair of homoclinic loops rooted at the origin [Fig. 3(f)]. Launching a weakly seeded antisymmetric state near the origin sends $A_1$ and $A_2$ around opposite loops before returning them toward zero, generating a single classical occupation pulse that peaks at 13.35 phonons per site at $\tau = C_0 t \simeq 1.26$ [Fig. 3(g)].

We evolve the dimer directly from the joint vacuum $|0, 0\rangle$ in the full two-site Fock basis. We find that quantum $k$-gap localization survives beyond the reduced pair approximation [Fig. 3(g)]. The mean occupation per site climbs to 16.00 at $\tau = 1.58$, falls to 7.67 near $\tau = 2.98$ under Kerr phase diffusion, and subsequently regrows—mirroring the burst-and-revival dynamics in Fig. 2(e). Near the burst peak ($\tau = 1.6$), the joint distribution $P(n_1, n_2)$ displays a striking checkerboard pattern [Fig. 3(h)]: local pair driving changes the total phonon number strictly by two while hopping transfers single phonons between sites without altering $n_1 + n_2$, locking the state to even total parity and populating even–even (0.507) and odd–odd (0.493) sectors almost equally. Under our $^{40}Ca^{+}$ benchmark ($\kappa/2\pi \simeq 17.0$ kHz, $h \simeq 2.26\%$), the quantum peak and partial return occur at about 30 and 56 μs within a 75 μs window.

We propose the two-ion dimer as a first experimental test. After sideband cooling to the ground state [13], we would calibrate $C_0$, $\kappa$, and $\gamma$ separately, apply the $2\omega_r$ drive and standing wave for a variable duration, and map local phonon numbers onto internal states for fluorescence readout [12]—suppressing hopping during detection to reconstruct $P(n_1, n_2)$, total parity, and site correlations. Unlike dispersive phonon counting based on intrinsic cross-Kerr couplings [21, 22], nonlinear $k$-gap saturation requires an optically induced kilohertz self-Kerr shift [20] that outpaces off-resonant photon scattering and trap electric-field heating [23] across the sub-millisecond window while keeping occupied states within the quartic regime. We can model longer chains in the same way using measured ion spacings and normal-mode overlaps.

## Conclusion

In summary, shifting periodic modulation from optical frequencies to megahertz trapped-ion motion offers a practical route to a quantum phononic time crystal. Combining Coulomb hopping, electronic pair driving, and optical Kerr nonlinearity connects classical and quantum $k$-gap localization on a single platform. Kerr phase shifts arrest and reverse the growth of a seeded wave, forming a single homoclinic pulse. Driving the motional vacuum generates entangled phonon pairs whose quantum phase diffusion prevents a full return to zero, producing burst-and-revival oscillations. Even a two-ion dimer exhibits these oscillations and parity-locked checkerboard correlations. Paired with single-quantum preparation and number-resolved readout, trapped-ion chains offer a bottom-up testbed for exploring the quantum nature of $k$-gap physics in time-varying media.

## Acknowledgements

We thank Liang Zhang, Jinze He, and Chenhao Pan for helpful discussions. This work was supported by the National Natural Science Foundation of China (Grant Nos. 2023X0201-417-03 and 12574403) and start-up funding from ShanghaiTech University.

[†]These authors contributed equally to this work.

[*]Corresponding authors: Y.P. yiming.pan@shanghaitech.edu.cn; J.Z. zj1589233@126.com

The authors declare no competing interests.

## Data and code availability

The numerical data and simulation codes supporting the findings of this study are available from the corresponding authors upon reasonable request.

# Methods

## A. Derivation of the parametrically driven DNLSE

Adopting the local radial-phonon description [15, 16], we define the total phonon-number operator $N_{\text{tot}} = \sum_n a_n^\dagger a_n$ and absorb static Coulomb and optical shifts into the calibrated site frequency $\omega_r$. In the laboratory frame, the resonant component of the $2\omega_r$ trap modulation reads $(i\hbar\kappa/2)\sum_n[\exp(-i\Omega_d t)a_n^{\dagger 2} - \exp(i\Omega_d t)a_n^2]$. Transforming to the frame rotating at $\Omega_d/2$ via $U(t) = \exp(-i\Omega_d t N_{\text{tot}}/2)$ ($|\psi_{\text{rot}}\rangle = U^\dagger|\psi_{\text{lab}}\rangle$) and applying the rotating-wave approximation—valid while coupling rates and occupied Kerr shifts remain far below $\omega_r$—yields

$$\frac{H_{\text{rot}}}{\hbar} = \sum_n \left[ \Delta a_n^\dagger a_n + C_0(a_{n+1}^\dagger a_n + \text{h.c.}) + \frac{i\kappa}{2}(a_n^{\dagger 2} - a_n^2) + \frac{\gamma}{2} a_n^{\dagger 2} a_n^2 \right], \quad (10)$$

where $\Delta = \omega_r - \Omega_d/2$ (we set $\Delta = 0$ in Eq. (1)). Heisenberg's equations of motion give

$$i\dot{a}_n = \Delta a_n + C_0(a_{n+1} + a_{n-1}) + i\kappa a_n^\dagger + \gamma a_n^\dagger a_n a_n. \quad (11)$$

Defining $A_n = e^{-i\pi/4}\langle a_n\rangle$ and factorizing $\langle a_n^\dagger a_n^2\rangle \simeq |\langle a_n\rangle|^2\langle a_n\rangle$ produces the coherent-field reference equation

$$i\dot{A}_n = \Delta A_n + C_0(A_{n+1} + A_{n-1}) + \kappa A_n^* + \gamma|A_n|^2 A_n. \quad (12)$$

This equation reduces to Eq. (2) at $\Delta = 0$. We do not use this mean-field approximation for quantum evolution from the vacuum. On a periodic chain, linearized Bloch perturbations obey $\mu_q^2 = (\Delta + 2C_0 \cos q)^2 - \kappa^2$ with $q = ka$.

## B. Quantum statistics, reduced pair ladder, and full dimer

*Linear pair generation.* For $N$ periodic sites, writing $a_q = N^{-1/2}\sum_n a_n e^{-iqn}$ ($q = 2\pi l/N$) decouples Eq. (10) at $\gamma = 0$ into conjugate pairs $(q, -q)$ governed by

$$\frac{H_q}{\hbar} = \Delta_q(n_q + n_{-q}) + i\kappa(a_q^\dagger a_{-q}^\dagger - a_q a_{-q}), \Delta_q = \Delta + 2C_0 \cos q. \quad (13)$$

(self-conjugate modes $q = 0, \pi$ carry single-mode squeezing with prefactor $i\kappa/2$). At $\Delta_q = 0$, vacuum evolution yields the two-mode squeezed state $P_m = \text{sech}^2(\kappa t) \tanh^{2m}(\kappa t)$ on $|m, m\rangle$ with $\langle m\rangle = \sinh^2(\kappa t)$ and vanishing mean fields $\langle a_{\pm q}\rangle = 0$ [11].

*Pair-ladder projection.* In momentum space, the on-site Kerr interaction reads

$$\frac{H_{\text{Kerr}}}{\hbar} = \frac{\gamma}{2N} \sum_{q_1,q_2,q_3} a_{q_1}^\dagger a_{q_2}^\dagger a_{q_3} a_{q_1+q_2-q_3}, \quad (14)$$

where momenta are taken modulo $2\pi$. Retaining terms diagonal in $(n_q, n_{-q})$ for uniform Bloch modes gives $(\gamma/N)(3m^2 - m)$ on $|m, m\rangle$, motivating Eq. (9) with

$$\mathcal{H}_{m,m} = \Gamma_{\mathrm{eff}}(3m^2 - m), \mathcal{H}_{m+1,m} = i\kappa(m + 1), \mathcal{H}_{m,m+1} = -i\kappa(m + 1), \quad (15)$$

where $H = H_{\mathrm{pair}}/\hbar$ (gauge-equivalent to $+\kappa(m + 1)$ under $|m, m\rangle \mapsto i^m|m, m\rangle$). This projection omits off-sector processes—such as $(\gamma/2N)(a_q^{\dagger 2}a_{-q}^2 + \mathrm{h.c.})$ at $q = \pi/2$—and thus serves as a reduced single-pair model rather than an exact solution of the 40-site chain.

*Full dimer.* For Fig. 3, we evolve the state under the exact two-site Hamiltonian

$$\frac{H_2}{\hbar} = C_0(a_1^\dagger a_2 + a_2^\dagger a_1) + \sum_{j=1}^{2} \left[ \frac{i\kappa}{2}(a_j^{\dagger 2} - a_j^2) + \frac{\gamma}{2} a_j^{\dagger 2} a_j^2 \right]. \quad (16)$$

which retains both normal modes $b_\pm = (a_1 \pm a_2)/2^{1/2}$ $(a_1^{\dagger 2} + a_2^{\dagger 2} = b_+^{\dagger 2} + b_-^{\dagger 2})$ with linear detunings $\pm C_0$ (both unstable for $\kappa > C_0$).

For the classical portraits, setting $A_j = e^{i\pi/4}\langle a_j\rangle^*$ (the complex conjugate of Eq. (2)), restricting to the antisymmetric subspace $A_2 = -A_1$, and writing $A_1 = X + iY$ gives the conserved Hamiltonian

$$H_{\mathrm{cl}}(X, Y) = \frac{C_0 - \kappa}{2} X^2 + \frac{C_0 + \kappa}{2} Y^2 - \frac{\gamma}{4}(X^2 + Y^2)^2. \quad (17)$$

whose $Y = 0$ cut and zero-energy contour appear in Fig. 3(e,f). In Fig. 3(g), we launch $A_1(0) = (3/8)^{1/2}(1 + i/3^{1/2})$ along the unstable eigendirection $(|A_1(0)|^2 = 0.5)$. In the quantum model, total parity $\Pi = \exp(i\pi N_{\mathrm{tot}})$ $(N_{\mathrm{tot}} = a_1^\dagger a_1 + a_2^\dagger a_2)$ and site-exchange symmetry commute with $H_2$, restricting $|0, 0\rangle$ evolution to even $n_1 + n_2$ with $\langle n_1\rangle = \langle n_2\rangle$. Experimental reconstruction of $P(n_1, n_2) = |\langle n_1, n_2|\psi\rangle|^2$ [Fig. 3(h)] [12] would need to account for readout infidelity, Fock truncation, and residual hopping during shelving.

## C. Numerical implementation and convergence

*Figure 1.* We integrate Eq. (2) on a periodic $N = 40$ chain using SciPy's adaptive eighth-order Runge–Kutta solver [24] over $0 \leq \tau = C_0 t \leq 30$ with $C_0/2\pi = 8.4887$ kHz, $\kappa/2\pi = 3$ kHz $(\kappa/C_0 \simeq 0.3534)$, $\gamma/C_0 = -0.15$, and seed Eq. (7). The linear $k$-gap reference sets $\gamma = 0$; the stable $q = \pm\pi/4$ reference $(\gamma = 0)$ uses unit initial occupation. Heatmaps show $\log_{10}|A_n|^2$ clipped below $10^{-2}$, and Fig. 1(i) tracks $|A_0|^2$.

*Figure 2.* We evaluate $c(\tau) = e^{-iH\tau/\nu}c(0)$ from $c_m(0) = \delta_{m,0}$ on the truncated basis $0 \leq m \leq 60$ with $\nu = C_0$. Panels (c–e) use $\kappa/\nu = 1$ and $\Gamma_{\text{eff}}/\nu = -0.15$ (or 0 for the linear reference) over $0 \leq \tau \leq 12$; panel (b) scans $15 \times 16$ uniform grids over $\kappa/\nu \in [0.5, 1.5]$ and $|\Gamma_{\text{eff}}|/\nu \in [0.10, 0.20]$.

*Figure 3.* We propagate $|0, 0\rangle$ under $H_2$ ($\kappa/C_0 = 2$, $\gamma/C_0 = -0.15$) on the truncated basis $0 \leq n_1, n_2 \leq 80$ over $0 \leq \tau \leq 4$ via sparse matrix-exponential action [25]. Panel (h) displays $n_1, n_2 \leq 40$ ($\simeq 10.9\%$ tail weight lies above this window). All simulations assume closed-system unitary dynamics.

Figures:

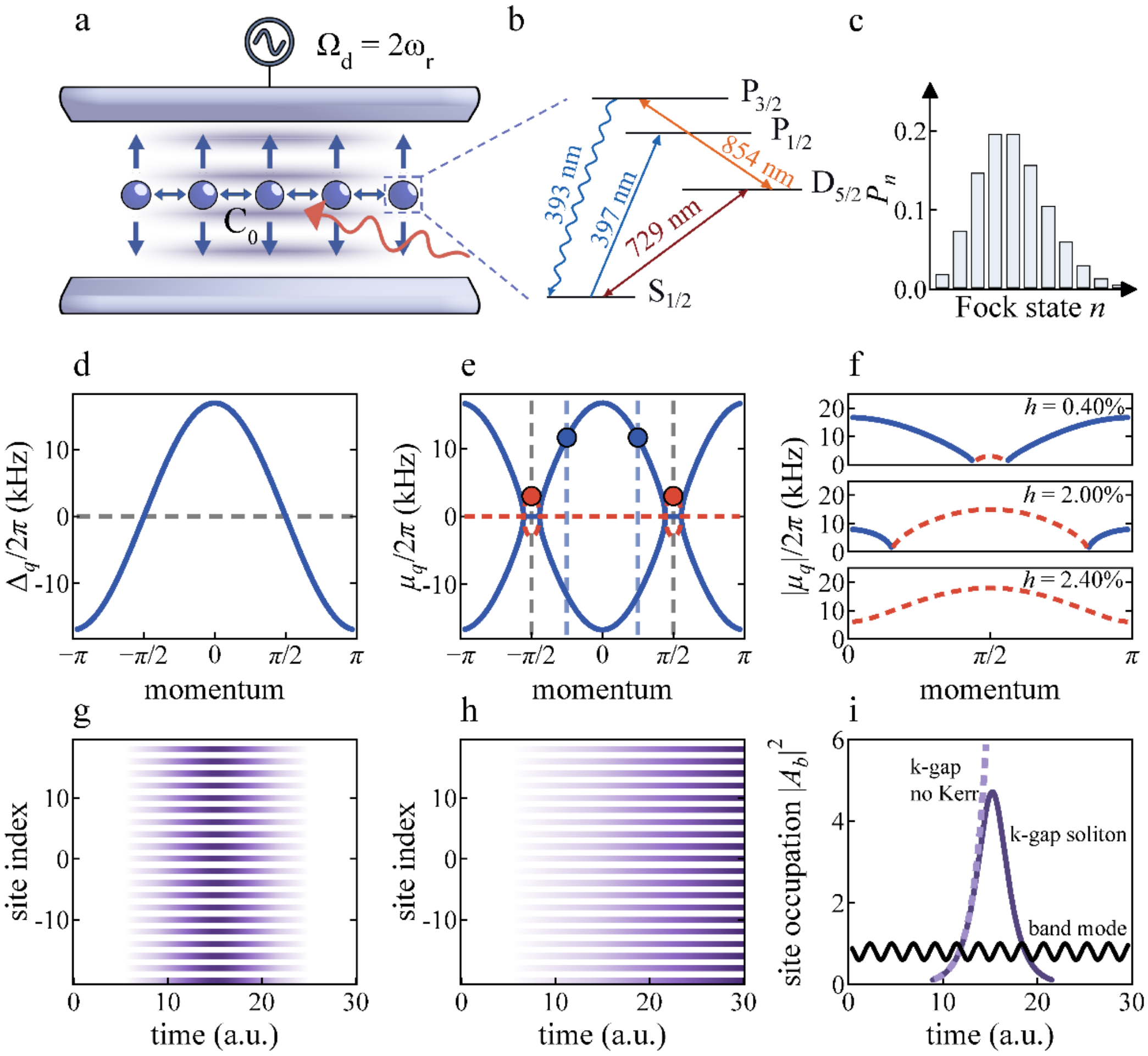

**Figure 1 | Trapped-ion quantum phononic time crystal, bulk *k*-gap and discrete soliton burst.** **(a)** Linear $^{40}Ca^{+}$ chain: radial phonons hop at rate $C_0$, a global trap modulation near $2\omega_r$ drives phonon pairs, and an optical standing wave supplies the on-site Kerr nonlinearity $\gamma$. **(b)** $^{40}Ca^{+}$ transitions for cooling, sideband mapping and fluorescence readout [12]. **(c)** Schematic phonon-number-resolved histogram. **(d)** Undriven dispersion $\Delta_q = 2C_0 \cos q$. **(e)** Real (solid) and imaginary (dashed) quasifrequencies $\mu_q$ at $\kappa/2\pi = 3$ kHz ($h = 0.40\%$); vertical lines mark the seeded modes $q = \pm\pi/2$ and the band reference $q = \pm\pi/4$. **(f)** $|\mu_q|$ for increasing modulation depth $h$, with $\kappa/2\pi$ in parentheses. **(g,h)** $\log_{10}|A_n|^2$ on a periodic $N = 40$ chain from the seed of Eq. (7), with (g) and without (h) Kerr nonlinearity. **(i)** Bright-site occupation for the discrete $k$-gap soliton, linear $k$-gap growth and a band mode. Unless stated otherwise, $C_0/2\pi = 8.49$ kHz, $\kappa/2\pi = 3$ kHz, $\gamma/C_0 = -0.15$ and $\tau = C_0 t$.

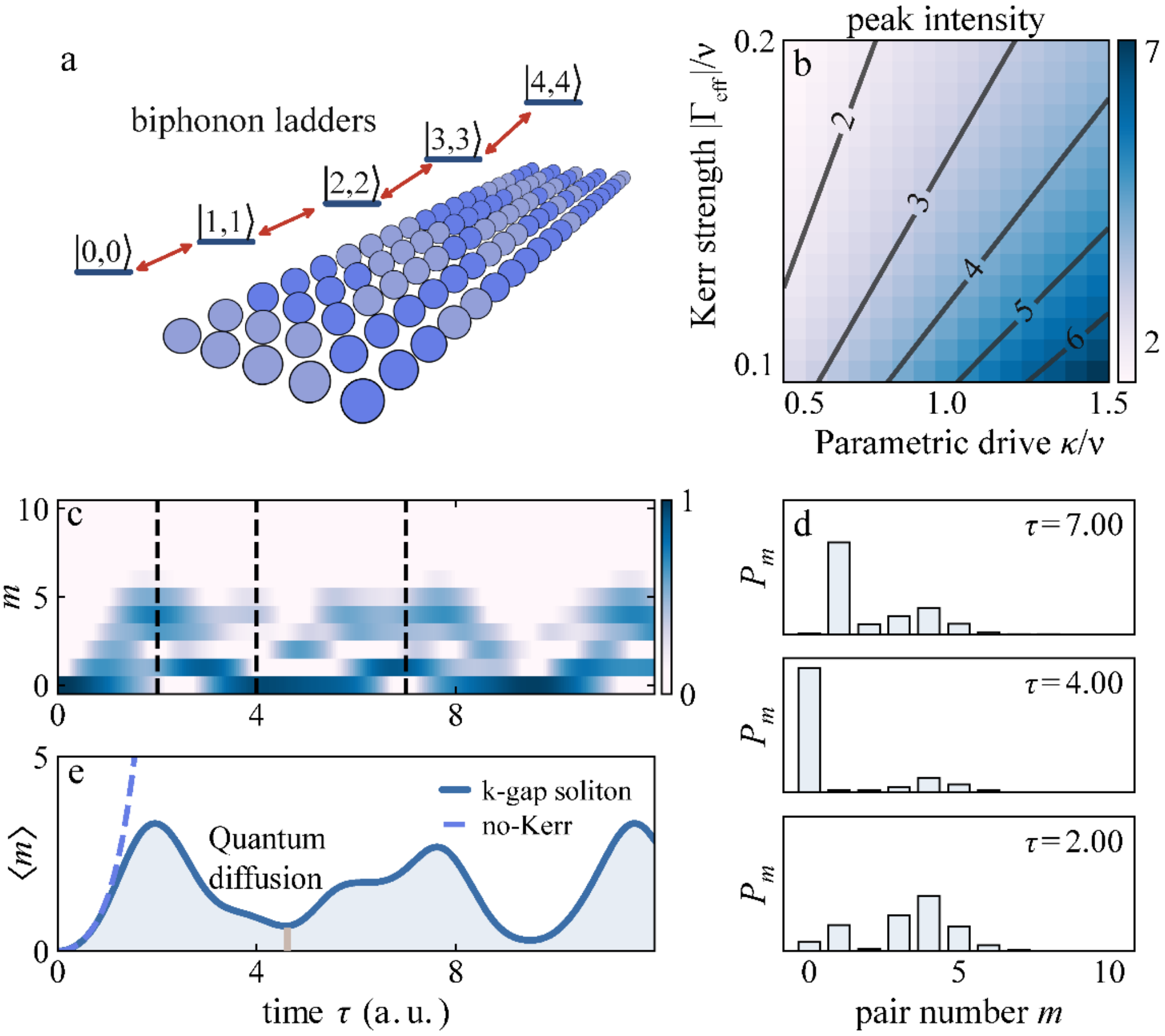

**Figure 2 | Vacuum-seeded phonon-pair entanglement and quantum phase diffusion.** **(a)** Twin-Fock ladder $|m, m\rangle$: the pair drive couples neighbouring rungs with strength $\kappa(m+1)$, while the Kerr shift $\Gamma_{\mathrm{eff}}(3m^2 - m)$ grows quadratically and arrests the climb. **(b)** First maximum of $\langle m \rangle$ versus $\kappa/\nu$ and $|\Gamma_{\mathrm{eff}}|/\nu$ ($\Gamma_{\mathrm{eff}} < 0$). **(c)** Pair-number distribution $P_m(\tau)$ starting from $|0, 0\rangle$. **(d)** Snapshots of $P_m$ at $\tau = 2$ (burst), 4 (partial return) and 7 (regrowth). **(e)** Mean pair number with (solid) and without (dashed) Kerr nonlinearity; the nonzero minimum reflects quantum phase diffusion. Panels (c) and (e) share the time axis, and vertical lines mark the snapshot times of (d). Panels (c–e) use $\kappa/\nu = 1$ and $\Gamma_{\mathrm{eff}}/\nu = -0.15$, with $\tau = \nu t$ and $\nu/2\pi = 8.49$ kHz.

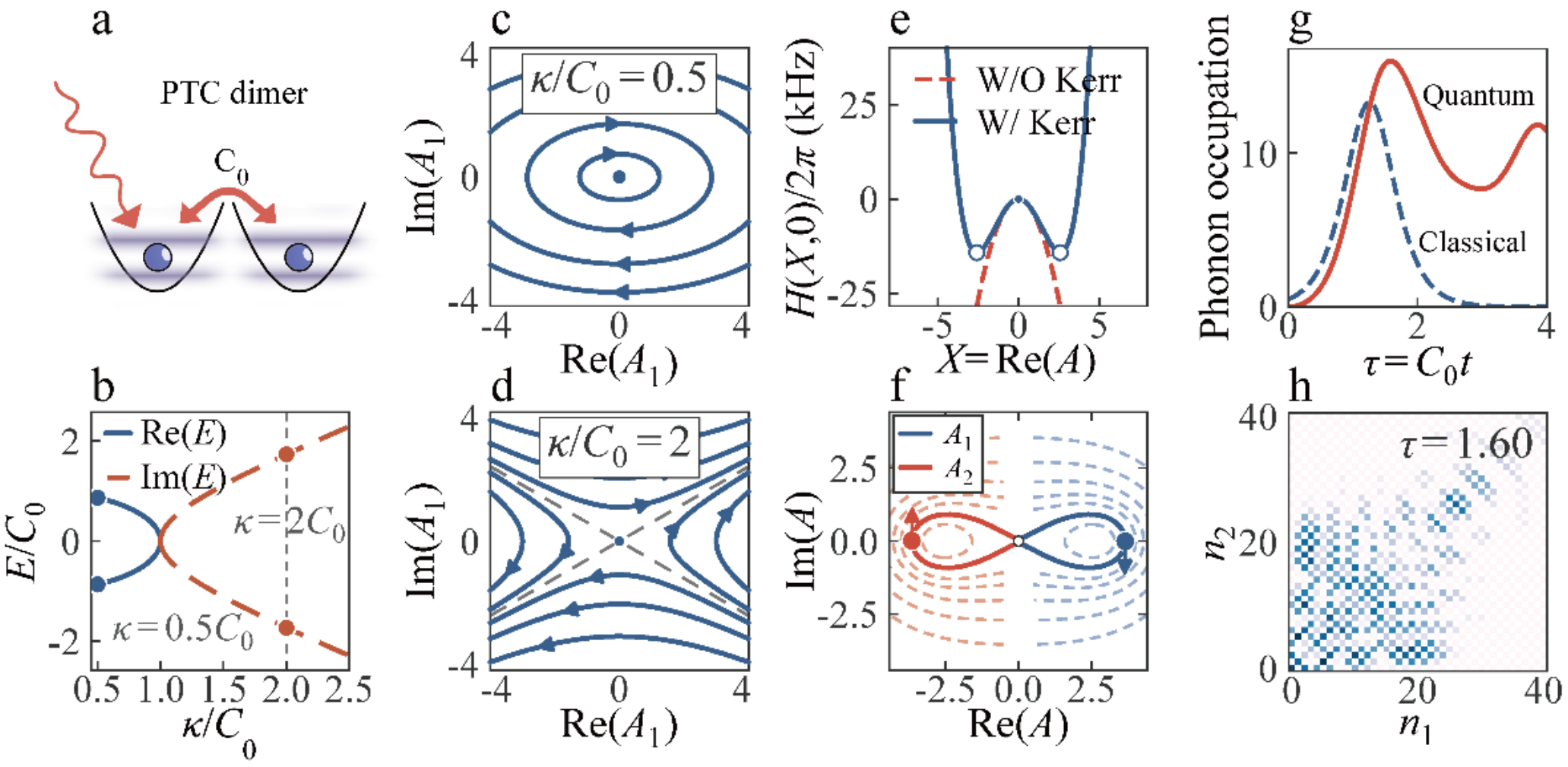

**Figure 3 | Quantum PTC dimer and parity-locked checkerboard correlations.** **(a)** Two-ion dimer with hopping $C_0$, uniform pair drive $\kappa$ and on-site Kerr nonlinearity $\gamma$. **(b)** Linear eigenvalues $E_{\pm}/C_0$; an exceptional point (EP) at $\kappa = C_0$ separates real and imaginary branches, and dots mark the parameters of (c) and (d). **(c,d)** Linear mean-field phase portraits ($\gamma = 0$) with closed orbits at $\kappa/C_0 = 0.5$ (c) and a hyperbolic saddle at $\kappa/C_0 = 2$ (d). **(e)** Classical Hamiltonian of the antisymmetric mode along $Y = 0$, without and with Kerr nonlinearity. **(f)** Figure-eight homoclinic loops traced by $A_1$ and $A_2 = -A_1$. **(g)** Mean occupation per site for the seeded classical pulse and the vacuum-initiated quantum evolution. **(h)** Joint distribution $P(n_1, n_2)$ at $\tau = 1.6$, showing the even-parity checkerboard. Panels (e–h) use $\kappa = 2C_0$ and $\gamma = -0.15C_0$, with $\tau = C_0t$.